\documentclass[11pt]{article}
\usepackage[margin=1in]{geometry}
\usepackage[T1]{fontenc}
\usepackage{lmodern}
\usepackage{microtype}
\usepackage{amsmath,amssymb,amsthm}
\usepackage{tikz}
\usetikzlibrary{arrows.meta,decorations.markings}
\colorlet{armSA}{blue!70!black}
\colorlet{armSB}{green!50!black}
\colorlet{armSC}{orange!85!black}
\colorlet{col0}{blue!70!black}
\colorlet{col1}{red!75!black}
\providecommand{\doi}[1]{\href{https://doi.org/#1}{doi:\nolinkurl{#1}}}
\usepackage{etoolbox}
\AtBeginEnvironment{thebibliography}{\small}
\usepackage[colorlinks=true,linkcolor=blue,citecolor=blue,urlcolor=blue]{hyperref}

\theoremstyle{plain}
\newtheorem{theorem}{Theorem}[section]
\newtheorem{lemma}[theorem]{Lemma}
\newtheorem{corollary}[theorem]{Corollary}
\newtheorem*{introtheorem}{Main Theorem}
\theoremstyle{definition}
\newtheorem{definition}[theorem]{Definition}
\newtheorem*{problem}{Open Problem}
\newtheorem*{question}{Question}
\numberwithin{equation}{section}

\title{Almost all pairs of convex polyhedra have no common unfolding}
\author{Erik D. Demaine\thanks{CSAIL, Massachusetts Institute of Technology, Cambridge, MA, USA.} \and Tonan Kamata\thanks{Japan Advanced Institute of Science and Technology, Nomi, Ishikawa, Japan.}}
\date{}

\begin{document}
\maketitle

\begin{abstract}
A common unfolding of two convex polyhedra of equal surface area is a simple polygon that is an unfolding of each of them, obtained by cutting the surface along a tree that need not follow the edges. To our knowledge, no pair of convex polyhedra was known to have none. We show that almost all pairs of convex polyhedra have no common unfolding: for any given numbers of vertices, the curvatures of the pairs that have one form a set of measure zero. Specifically, two convex polyhedra have no common unfolding if their vertices cannot be partitioned into three nonempty sets in each of which the curvatures on one polyhedron minus those on the other sum to a multiple of $\pi$ (genericity), and some field embedding moves the curvatures, as angles modulo $2\pi$, to positive numbers with sum $2\pi$ on one polyhedron and negative numbers with sum $-2\pi$ on the other (Galois separation). The proof expresses the area of a common unfolding, through the cut tree of either polyhedron, as the signed area of a closed polygonal line whose vertices solve a finite system of linear equations, and shows that after the field embedding one expression is $\le0$ and the other $\ge0$.
\end{abstract}

\section{Introduction}
\label{sec:intro}

An unfolding of a convex polyhedron is a simple polygon obtained by cutting the surface of the convex polyhedron along a tree and spreading it in the plane without overlap. When two convex polyhedra of equal surface area have the same simple polygon as an unfolding, the polygon is called a common unfolding of the two polyhedra. Common unfoldings have been found for many pairs, but, to our knowledge, no pair was known to have none when the cuts may follow arbitrary trees. The best known instance of this problem is the following.

\begin{problem}[{M.~Demaine 1998, F.~Hurtado 2000, E.~Pegg 2000; see \cite[Open Problem~25.31]{DO}}]
Do two distinct Platonic solids have a common unfolding? For example, do a cube and a regular tetrahedron have one?
\end{problem}

\paragraph{Our results.}
We show that almost all pairs of convex polyhedra have no common unfolding, for any numbers of vertices of the two polyhedra and with respect to the Lebesgue measure on the curvatures of the vertices. The curvature $\kappa_v\in(0,2\pi)$ of a vertex $v$ is $2\pi$ minus the total angle at $v$; the curvatures of a convex polyhedron sum to $4\pi$. A pair is \textbf{generic} (Definition~\ref{def:generic}) if the vertices of the two polyhedra cannot be divided into three nonempty groups in each of which the curvatures on one polyhedron minus those on the other sum to a multiple of $\pi$, and \textbf{Galois separated} (Definition~\ref{def:separated}) if some field embedding moves the curvatures, as angles modulo $2\pi$, to positive numbers with sum $2\pi$ on one polyhedron and negative numbers with sum $-2\pi$ on the other, whereas the curvatures themselves sum to $4\pi$ on each.

\begin{introtheorem}[Theorem~\ref{thm:main}]
If a pair $(Q^0,Q^1)$ of convex polyhedra is generic and Galois separated, then $Q^0$ and $Q^1$ have no common unfolding.
\end{introtheorem}

Both conditions hold if the numbers $e^{i\kappa_v}$, with one vertex of each polyhedron omitted, satisfy no polynomial relation with rational coefficients (Lemmas~\ref{lem:alg-generic} and~\ref{lem:alg-separated}), so for given numbers of vertices, no pair has a common unfolding unless its curvatures lie in a set of measure zero (Corollary~\ref{cor:almost-all}).

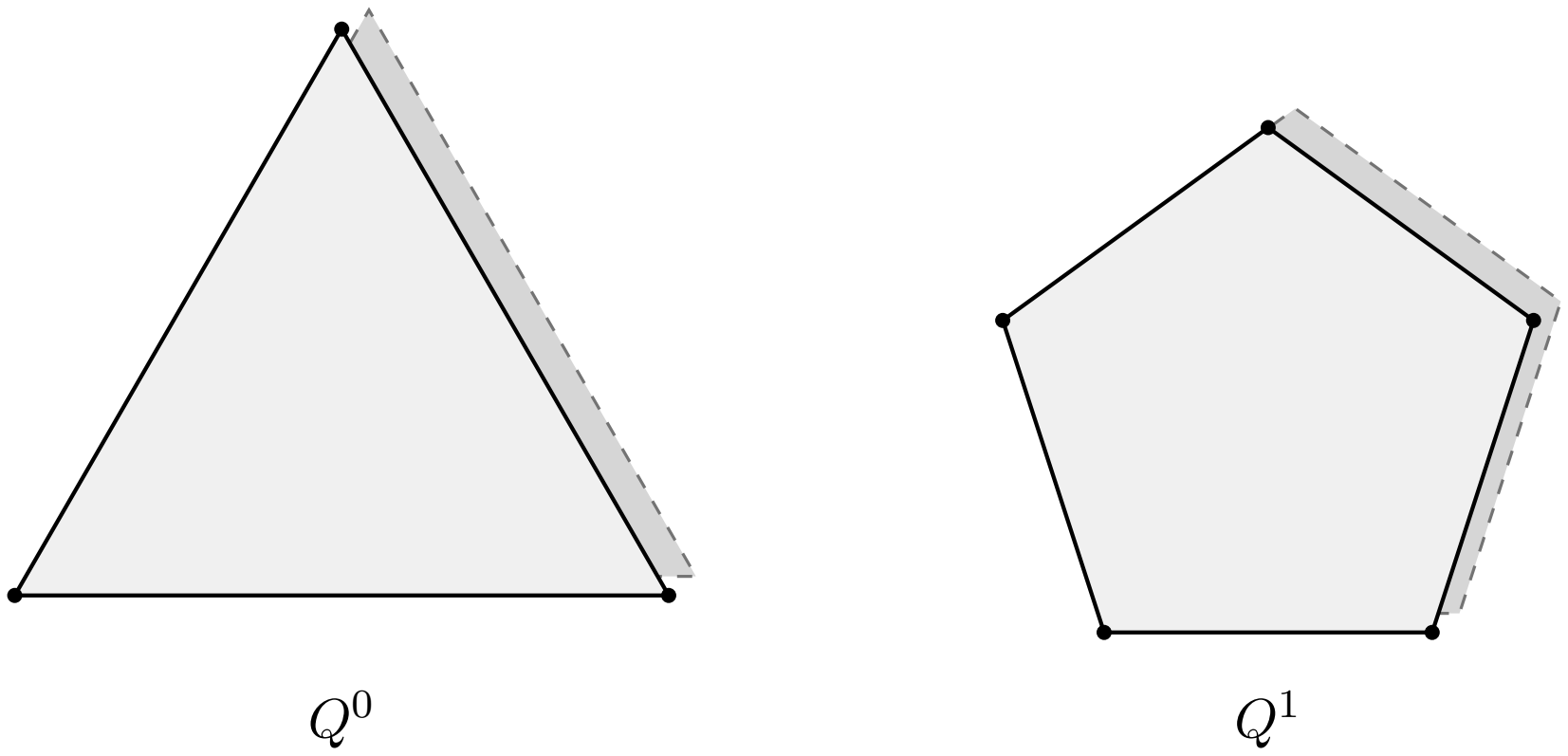
\begin{figure}[t]
\centering
\begin{tikzpicture}
\fill[black!16] (-2.0900,-1.1834)--(2.4700,-1.1834)--(0.1900,2.7657)--cycle;
\draw[black!55,line width=0.6pt,dashed] (-2.0900,-1.1834)--(2.4700,-1.1834)--(0.1900,2.7657)--cycle;
\fill[black!6] (-2.2800,-1.3164)--(2.2800,-1.3164)--(0.0000,2.6327)--cycle;
\draw[black,line width=0.8pt] (-2.2800,-1.3164)--(2.2800,-1.3164)--(0.0000,2.6327)--cycle;
\fill (-2.2800,-1.3164) circle (1.5pt);
\fill (2.2800,-1.3164) circle (1.5pt);
\fill (0.0000,2.6327) circle (1.5pt);
\node at (0.0000,-2.1823) {$Q^0$};
\fill[black!16] (5.5062,-1.4413)--(7.7938,-1.4413)--(8.5008,0.7343)--(6.6500,2.0790)--(4.7992,0.7343)--cycle;
\draw[black!55,line width=0.6pt,dashed] (5.5062,-1.4413)--(7.7938,-1.4413)--(8.5008,0.7343)--(6.6500,2.0790)--(4.7992,0.7343)--cycle;
\fill[black!6] (5.3162,-1.5743)--(7.6038,-1.5743)--(8.3108,0.6013)--(6.4600,1.9460)--(4.6092,0.6013)--cycle;
\draw[black,line width=0.8pt] (5.3162,-1.5743)--(7.6038,-1.5743)--(8.3108,0.6013)--(6.4600,1.9460)--(4.6092,0.6013)--cycle;
\fill (5.3162,-1.5743) circle (1.5pt);
\fill (7.6038,-1.5743) circle (1.5pt);
\fill (8.3108,0.6013) circle (1.5pt);
\fill (6.4600,1.9460) circle (1.5pt);
\fill (4.6092,0.6013) circle (1.5pt);
\node at (6.4600,-2.1823) {$Q^1$};
\end{tikzpicture}
\caption{A doubly covered equilateral triangle $Q^0$ (left) and a doubly covered regular pentagon $Q^1$ (right), with side lengths chosen so that the areas are equal. Each is drawn as its front layer with the back layer offset behind it. The curvatures are $4\pi/3$ at each vertex of $Q^0$ and $4\pi/5$ at each vertex of $Q^1$.}
\label{fig:dihedra}
\end{figure}

\paragraph{Toward the Open Problem.}
The conditions hold for some pairs with few vertices whose curvatures are equal on each polyhedron and rational multiples of $\pi$, such as the doubly covered triangle and pentagon of Figure~\ref{fig:dihedra}. They fail for every pair containing a Platonic solid, because of the parity of its number of vertices (Section~\ref{sec:conclusion}).

\paragraph{The proof.}
Let $(P,f_0,f_1)$ be a common unfolding of $Q^0$ and $Q^1$, where $f_s$ glues the boundary of $P$ to the cut tree $T^s$ of $Q^s$. The proof has five steps.
\begin{enumerate}
\item \emph{Finiteness.} In a variant $B$ of the Vertex Matching Diagram of \cite{DKU}, which joins $f_0(p)$ and $f_1(p)$ for each $p\in\partial P$, the components containing a node of $T^0$ or $T^1$, that is, a vertex or a Steiner point (a branching point that is not a vertex), are finite if the pair is generic (Theorem~\ref{thm:fin-generic}). Their edges form a finite set $E\subset\partial P$.
\item \emph{Equations and area.} The positions of the points of $E$ satisfy linear equations, the gluing equations along both cut trees, whose coefficients are products of the numbers $z_v=e^{i\kappa_v}$ of the vertices $v$ and lie in the field $F$ they generate; the area of $P$ is the value at these positions of a quadratic expression $\mathcal A$, the signed area (Section~\ref{sec:equations}).
\item \emph{Field embeddings.} Applying to the coefficients a unitary field embedding $\sigma$ of $F$, one that keeps every $z_v$ on the unit circle (Definition~\ref{def:separated}), does not change whether $\mathcal A$ vanishes on all solutions (Lemma~\ref{lem:compat}).
\item \emph{Sign.} If $\sigma$ is as in the definition of Galois separation, the equations along $T^0$ force $\mathcal A\le0$ and those along $T^1$ force $\mathcal A\ge0$, so $\mathcal A=0$ on all solutions (Lemma~\ref{lem:sign}). This rests on the semidefiniteness of the signed area when the angles at the vertices have one sign and sum $\pm2\pi$ (Lemma~\ref{lem:definite}); for the actual curvatures the sum is $4\pi$, and this gives no sign.
\item \emph{Contradiction.} By the third step, $\mathcal A=0$ on all solutions before applying $\sigma$, contradicting $\operatorname{area}(P)>0$ (Section~\ref{sec:proof}).
\end{enumerate}

\paragraph{Related work.}
In 1975, Shephard \cite{Shephard} pointed out that a polygon may fold into two different polyhedra, and in 1979, Powarzynski and Spiegel \cite{PS} observed that seven of the eleven edge unfoldings of the regular octahedron also fold into a nonconvex octahedron made of three regular tetrahedra. Demaine, Demaine, Lubiw, and O'Rourke \cite{DDLO} showed that every convex polygon folds into infinitely many convex polyhedra, and Demaine, Demaine, Itoh, Lubiw, Nara, and O'Rourke \cite{DDILNO} that every convex polyhedron has a common unfolding with some other convex polyhedron.

For prescribed pairs, the search has concentrated on boxes and on polyhedra related to the regular tetrahedron. Mitani and Uehara \cite{MU} gave infinitely many polygons that fold into two incongruent boxes, Xu, Horiyama, Shirakawa, and Uehara \cite{XHSU} found common unfoldings of three incongruent boxes, and Qian, Wang, Subercaseaux, and Heule \cite{QEtAl} showed with SAT solvers that any two boxes with integer edge lengths and equal surface area at most $86$ have a common unfolding along the unit grid. Araki, Horiyama, and Uehara \cite{AHU} found common unfoldings of the regular tetrahedron and two Johnson--Zalgaller solids, and Biswas and Demaine \cite{BD} constructed polygons that each fold into twelve distinct convex polyhedra, among them prisms, antiprisms, tetrahedra, and wedges. Shirakawa, Horiyama, and Uehara \cite{SHU} constructed common unfoldings of a cube and almost regular tetrahedra.

Nonexistence has so far been proved only for restricted unfoldings. Horiyama and Uehara \cite{HU} showed that no edge unfolding of a Platonic solid other than the regular tetrahedron folds into a regular tetrahedron, and Qian, Wang, Subercaseaux, and Heule \cite{QEtAl} found three boxes of surface area $46$ with no common unfolding along the unit grid; both results rest on the finiteness of the candidates. When the cuts may follow arbitrary trees, the candidates form a continuum. The only result on nonexistence in this case concerns size: Arseneva, Demaine, Kamata, and Uehara \cite{ADKU} showed that, for certain pairs of doubly covered triangles, every common unfolding has at least $300$ vertices.

How the relation of having a common unfolding connects polyhedra has also been studied. Demaine, Demaine, Diomidova, Kamata, Uehara, and Zhang \cite{DDDKUZ} showed that any two Platonic solids are connected by a sequence of $O(1)$ polyhedra in which consecutive ones have a common unfolding, and Chung, Demaine, Diomidova, Kamata, Lynch, Uehara, and Zhang \cite{CDDKLUZ} that any two polyhedral manifolds of equal surface area are connected by a 2-step refolding, that is, through a third polyhedral manifold that has a common unfolding with each of them.

\paragraph{Techniques.}
Our proof compares the signs of the area, a Hermitian form in the positions, before and after a field embedding. Thurston \cite{Thurston} showed that, for $r$ cone points on the sphere with prescribed curvatures in $(0,2\pi)$, the area is a Hermitian form of signature $(1,r-3)$, which is indefinite for $r\ge4$. Deligne and Mostow \cite{DM} observed that a Galois conjugation of the weights can change the signature of the Hermitian form attached to hypergeometric monodromy, and characterized arithmeticity of the monodromy group by the definiteness of the conjugate forms. In dissection problems, identities between areas survive field embeddings while positivity need not: a square can be tiled by rectangles similar to a $u\times1$ rectangle if and only if $u$ is algebraic and all its conjugates have positive real part \cite{FR,LS}, and, for a subfield $K$ of $\mathbb R$, a polygon can be tiled by polygons whose edge lengths have ratios in $K$ only if its area, as a quadratic form in the edge lengths pulled back by the $K$-linear maps $\mathbb R\to\mathbb R$, is positive semidefinite \cite{Kenyon}. In our setting the embedded curvatures sum to $\pm2\pi$ and enter through a cut tree rather than a metric, and we prove the semidefiniteness directly from the rotations about the vertices (Lemma~\ref{lem:definite}).

\section{Galois separated pairs}
\label{sec:galois}

\begin{definition}[Convex polyhedron, vertex, curvature]
\label{def:polyhedron}
A convex polyhedron $Q$ is a surface homeomorphic to the sphere with a metric that is locally isometric to the plane except at finitely many points, called the vertices of $Q$, each of total angle less than $2\pi$; we write $V(Q)$ for the set of vertices and $r$ for their number. For $x\in Q$, the curvature is $\kappa_x=2\pi-(\text{total angle at }x)$, and we set $z_x=e^{i\kappa_x}$.
\end{definition}

By Alexandrov's theorem \cite{Alexandrov}, such a surface is the boundary of a convex polytope in $\mathbb R^3$ or a doubly covered convex polygon. For a vertex $v$ we have $\kappa_v\in(0,2\pi)$, so $|z_v|=1$ and $z_v\ne1$; at every other point $\kappa_x=0$ and $z_x=1$.

\begin{theorem}[Gauss--Bonnet (Descartes)]
\label{thm:gauss-bonnet}
For a convex polyhedron $Q$, $\sum_{v\in V(Q)}\kappa_v=4\pi$.
\end{theorem}

Hence $\prod_{v\in V(Q)}z_v=1$ for every convex polyhedron $Q$.

\begin{definition}[Generic pair]
\label{def:generic}
For a pair $(Q^0,Q^1)$ of convex polyhedra and a set $X\subset V(Q^0)\sqcup V(Q^1)$, set
\[\kappa(X)=\sum_{v\in X\cap V(Q^0)}\kappa_v-\sum_{v\in X\cap V(Q^1)}\kappa_v.\]
The pair $(Q^0,Q^1)$ is generic if $V(Q^0)\sqcup V(Q^1)$ has no partition into three nonempty sets $X$ with $\kappa(X)\in\pi\mathbb Z$.
\end{definition}

The partition into $V(Q^0)$ and $V(Q^1)$, with $\kappa(X)=4\pi$ and $-4\pi$, always exists, and genericity excludes any partition into more than two such sets.

For example, let $Q^0$ be a doubly covered equilateral triangle and $Q^1$ a doubly covered regular pentagon. At each vertex of a doubly covered regular $n$-gon the total angle is $2(\pi-2\pi/n)$, so the curvature is $4\pi/n$: it is $4\pi/3$ on $Q^0$ and $4\pi/5$ on $Q^1$. If $X$ contains $i$ vertices of $Q^0$ and $j$ vertices of $Q^1$, then $\kappa(X)=\frac{4\pi}{15}(5i-3j)$, which lies in $\pi\mathbb Z$ if and only if $15$ divides $5i-3j$, that is, $3$ divides $i$ and $5$ divides $j$. Since $0\le i\le 3$ and $0\le j\le 5$, such a set $X$ is $\emptyset$, $V(Q^0)$, $V(Q^1)$ or $V(Q^0)\sqcup V(Q^1)$, and no three disjoint nonempty ones exist, so the pair $(Q^0,Q^1)$ is generic.

\begin{definition}[Unitary embedding, Galois separated pair]
\label{def:separated}
Let $(Q^0,Q^1)$ be a pair of convex polyhedra, and set $F=\mathbb Q\bigl(z_v : v\in V(Q^0)\sqcup V(Q^1)\bigr)$. A field embedding $\sigma\colon F\to\mathbb C$ is unitary if $|\sigma(z_v)|=1$ for all $v\in V(Q^0)\sqcup V(Q^1)$. The pair $(Q^0,Q^1)$ is Galois separated if there are a unitary field embedding $\sigma\colon F\to\mathbb C$ and real numbers $\theta_v$ with $\sigma(z_v)=e^{i\theta_v}$, for $v\in V(Q^0)\sqcup V(Q^1)$, satisfying the conditions (S1) and (S2).
\begin{itemize}
\item (S1) $\theta_v>0$ for all $v\in V(Q^0)$, and $\sum_{v\in V(Q^0)}\theta_v=2\pi$.
\item (S2) $\theta_v<0$ for all $v\in V(Q^1)$, and $\sum_{v\in V(Q^1)}\theta_v=-2\pi$.
\end{itemize}
\end{definition}

By Theorem~\ref{thm:gauss-bonnet}, the curvatures are positive and sum to $4\pi$ on both polyhedra, whereas the angles $\theta_v$ sum to $2\pi$ on $Q^0$ and to $-2\pi$ on $Q^1$. Since $\prod_{v\in V(Q^s)}\sigma(z_v)=\sigma(1)=1$, the sum of the $\theta_v$ over $V(Q^s)$ is a multiple of $2\pi$, so $2\pi$ is the smallest possible absolute value of the sum for nonzero angles of one sign.

For example, the pair of the doubly covered triangle $Q^0$ and pentagon $Q^1$ above is Galois separated. With $\omega=e^{2\pi i/15}$, we have $z_v=e^{4\pi i/3}=\omega^{10}$ on $Q^0$ and $z_v=e^{4\pi i/5}=\omega^{6}$ on $Q^1$, so $F\subset\mathbb Q(\omega)$. Since $2$ is prime to $15$, $\omega\mapsto\omega^2$ defines an automorphism of $\mathbb Q(\omega)$; let $\sigma$ be its restriction to $F$. Then $\sigma(z_v)$ is $\omega^{20}=e^{2\pi i/3}$ on $Q^0$ and $\omega^{12}=e^{-2\pi i/5}$ on $Q^1$, so $\theta_v=2\pi/3$ for the three vertices of $Q^0$ and $\theta_v=-2\pi/5$ for the five vertices of $Q^1$ satisfy (S1) and (S2).

\begin{theorem}[Main theorem]
\label{thm:main}
If a pair $(Q^0,Q^1)$ of convex polyhedra is generic and Galois separated, then $Q^0,Q^1$ have no common unfolding.
\end{theorem}

\begin{corollary}[Almost all curvatures]
\label{cor:almost-all}
Fix $r_0,r_1\ge3$. For all $\kappa\in\mathbb R^{r_0-1}\times\mathbb R^{r_1-1}$ outside a countable union of closed sets of measure zero, the following holds. If $Q^s$ is a convex polyhedron with vertices $v^s_1,\dots,v^s_{r_s}$ for $s=0,1$, and $\kappa$ is the vector of the curvatures $\kappa_{v^s_i}$ for $i<r_s$, then $Q^0$ and $Q^1$ have no common unfolding.
\end{corollary}

The curvature of the last vertex of each polyhedron is determined by the others (Theorem~\ref{thm:gauss-bonnet}). Scaling a polyhedron does not change its curvatures, so the condition of equal surface area does not restrict $\kappa$.

\section{Unfoldings and finiteness}
\label{sec:finite}

We identify the plane with $\mathbb C$.

\begin{definition}[Unfolding, cut tree, common unfolding]
\label{def:unfolding}
An unfolding $(P,f)$ of a convex polyhedron $Q$ is a pair of a simple polygon $P\subset\mathbb C$ and a continuous map $f\colon P\to Q$ such that $T=f(\partial P)$ is a finite tree that is a union of finitely many geodesic segments of $Q$ and contains all vertices of $Q$, and $f$ maps the interior of $P$ to $Q\setminus T$ locally isometrically and bijectively. $T$ is called the cut tree of $(P,f)$. A common unfolding of convex polyhedra $Q^0,Q^1$ is a triple $(P,f_0,f_1)$ such that $(P,f_0)$ and $(P,f_1)$ are unfoldings of $Q^0$ and $Q^1$, with cut trees $T^0$ and $T^1$.
\end{definition}

We orient $\partial P$ counterclockwise and write $\alpha(p)\in(0,2\pi)$ for the interior angle of $P$ at $p\in\partial P$; the finitely many points with $\alpha(p)\ne\pi$ are the corners of $P$.

\begin{definition}[Occurrence, node]
\label{def:occurrence}
Let $(P,f)$ be an unfolding of a convex polyhedron $Q$ and $T$ its cut tree.
\begin{itemize}
\item An occurrence of $x\in T$ is a point of $(f|_{\partial P})^{-1}(x)$.
\item Near $x\in T$, $T$ is a union of finitely many geodesic segments from $x$ meeting only at $x$; their number is the degree $\deg x$.
\item A node of $T$ is a point whose degree is not $2$, or a vertex of $Q$; there are finitely many. A node that is not a vertex is called a Steiner point.
\end{itemize}
\end{definition}

\begin{definition}[Tour, $T_{e,y}$]
\label{def:tour}
A tour of a finite tree is a closed walk in it that traverses every edge exactly once in each direction, considered up to the choice of its starting point; its visits are the terms of the walk. For an edge $e$ with ends $x,y$, let $T_{e,y}$ be the set of nodes of the component containing $y$ of the tree with $e$ removed, and $|T_{e,y}|$ its number.
\end{definition}

Since $e$ is the only edge joining $T_{e,y}$ to the other nodes, the visits of a tour from its arrival at $y$ along $e$ to its next departure from $y$ along $e$ are exactly the visits of the nodes of $T_{e,y}$, and its traversals in between are those of the edges joining these nodes.

\begin{lemma}[The boundary runs around the cut tree]
\label{lem:boundary}
Let $(P,f)$ be an unfolding of a convex polyhedron $Q$, $T$ its cut tree, $N\subset T$ a finite set containing the nodes, $T_N$ the tree whose nodes are the points of $N$ and whose edges are the closures of the components of $T\setminus N$, and $X_N=(f|_{\partial P})^{-1}(N)$ the set of occurrences of the points of $N$.
\begin{enumerate}
\item[(i)] A point $x\in T$ has $\deg x$ occurrences, and the interior angles at them sum to $2\pi-\kappa_x$.
\item[(ii)] The points of $X_N$ divide $\partial P$ into arcs, each of which $f$ maps onto an edge of $T_N$ preserving arc length; each edge is the image of exactly two arcs, traversing it in opposite directions. In the order of $\partial P$, the edges of the arcs form a tour of $T_N$ whose visits are the points of $X_N$.
\end{enumerate}
\end{lemma}

\begin{proof}
(i) Let $p\in\partial P$, $x=f(p)$, and let $S_p$ be a small closed sector of $P$ at $p$, of angle $\alpha(p)$. By continuity, $f$ maps the interior of $S_p$ into a small disk around $x$ minus $T$, which consists of $\deg x$ flat sectors bounded by radii of $T$, of total angle $2\pi-\kappa_x$. Being injective and locally isometric there, $f$ is an isometry on the interior of $S_p$ for the intrinsic metrics, hence on $S_p$. So $p$ is the only occurrence of $x$ in $S_p$, and $f(S_p)$ is a sector at $x$ of angle $\alpha(p)$ whose two bounding radii are images of $\partial P$ and lie in $T$; hence $f(S_p)$ is one of the $\deg x$ sectors. By compactness of $\partial P$, $x$ has finitely many occurrences. Their sectors are distinct because $f$ is injective on the interior of $P$, and each of the $\deg x$ sectors arises, because points of it converging to $x$ have preimages accumulating at an occurrence of $x$.

(ii) By (i), $X_N$ is finite. Orient $Q$ so that $f$ preserves orientation on the interior of $P$, which lies to the left of $\partial P$. A component of $\partial P\setminus X_N$ is an open arc that $f$ maps, by the proof of (i), locally isometrically into the interior of an edge $e$ of $T_N$, with its ends to the ends of $e$, hence onto it, with a fixed side of $e$ on its left. By (i), each interior point of $e$ has two occurrences, one with each side of $e$ on the left, so exactly two components lie over $e$, traversing it in opposite directions. Consecutive arcs share an end, so their edges form a closed walk, which by the above is a tour.
\end{proof}

\begin{figure}[t]
\centering
\begin{tikzpicture}
\fill[black!6] (-6.6300,0.0520)--(-4.0300,0.0520)--(-5.3300,2.3037)--cycle;
\draw[black!55,line width=0.6pt] (-6.6300,0.0520)--(-4.0300,0.0520)--(-5.3300,2.3037)--cycle;
\draw[armSA,line width=1.6pt] (-5.4080,0.9100)--(-6.6300,0.0520);
\draw[armSB,line width=1.6pt] (-5.4080,0.9100)--(-4.0300,0.0520);
\draw[armSC,line width=1.6pt] (-5.4080,0.9100)--(-4.9660,0.0520);
\draw[armSC,dashed,line width=1.6pt] (-4.9660,0.0520)--(-5.3300,2.3037);
\fill (-6.6300,0.0520) circle (1.5pt);
\node at (-6.9227,-0.1170) {$A$};
\fill (-4.0300,0.0520) circle (1.5pt);
\node at (-3.7373,-0.1170) {$B$};
\fill (-5.3300,2.3037) circle (1.5pt);
\node at (-5.3300,2.6417) {$C$};
\fill (-5.4080,0.9100) circle (1.5pt);
\node at (-5.5819,1.1998) {$S$};
\fill[white] (-4.9660,0.0520) circle (1.5pt);\draw (-4.9660,0.0520) circle (1.5pt);
\node at (-4.9660,-0.2860) {$M$};
\fill[black!6] (1.3000,2.2517)--(-0.8320,1.4411)--(-1.3540,0.6293)--(0.0000,0.0000)--(1.2220,0.8580)--(2.6000,0.0000)--(4.0320,0.7644)--(3.0680,0.8106)--cycle;
\draw[armSC,line width=1.6pt,postaction={decorate},decoration={markings,mark=at position 0.55 with {\arrow{Stealth}}}] (1.3000,2.2517)--(-0.8320,1.4411);
\draw[armSC,line width=1.6pt,postaction={decorate},decoration={markings,mark=at position 0.55 with {\arrow{Stealth}}}] (-0.8320,1.4411)--(-1.3540,0.6293);
\draw[armSA,line width=1.6pt,postaction={decorate},decoration={markings,mark=at position 0.55 with {\arrow{Stealth}}}] (-1.3540,0.6293)--(0.0000,0.0000);
\draw[armSA,line width=1.6pt,postaction={decorate},decoration={markings,mark=at position 0.55 with {\arrow{Stealth}}}] (0.0000,0.0000)--(1.2220,0.8580);
\draw[armSB,line width=1.6pt,postaction={decorate},decoration={markings,mark=at position 0.55 with {\arrow{Stealth}}}] (1.2220,0.8580)--(2.6000,0.0000);
\draw[armSB,line width=1.6pt,postaction={decorate},decoration={markings,mark=at position 0.55 with {\arrow{Stealth}}}] (2.6000,0.0000)--(4.0320,0.7644);
\draw[armSC,line width=1.6pt,postaction={decorate},decoration={markings,mark=at position 0.55 with {\arrow{Stealth}}}] (4.0320,0.7644)--(3.0680,0.8106);
\draw[armSC,line width=1.6pt,postaction={decorate},decoration={markings,mark=at position 0.55 with {\arrow{Stealth}}}] (3.0680,0.8106)--(1.3000,2.2517);
\fill (1.3000,2.2517) circle (1.5pt);
\node at (1.3118,2.6155) {$C$};
\fill[white] (-0.8320,1.4411) circle (1.5pt);\draw (-0.8320,1.4411) circle (1.5pt);
\node at (-1.1820,1.5411) {$M_1$};
\fill (-1.3540,0.6293) circle (1.5pt);
\node at (-1.7168,0.5994) {$S_1$};
\fill (0.0000,0.0000) circle (1.5pt);
\node at (-0.3020,-0.2032) {$A$};
\fill (1.2220,0.8580) circle (1.5pt);
\node at (1.2220,0.4940) {$S_2$};
\fill (2.6000,0.0000) circle (1.5pt);
\node at (2.9083,-0.1935) {$B$};
\fill (4.0320,0.7644) circle (1.5pt);
\node at (4.3959,0.7539) {$S_3$};
\fill[white] (3.0680,0.8106) circle (1.5pt);\draw (3.0680,0.8106) circle (1.5pt);
\node at (3.1882,1.1542) {$M_2$};
\node at (0.7345,1.1564) {$P$};
\node at (-5.3300,-0.8094) {$Q$};
\end{tikzpicture}
\caption{Left: the doubly covered equilateral triangle $Q=Q^0$ of Figure~\ref{fig:dihedra}, with curvature $4\pi/3$ at each vertex, and a cut tree $T$ of $Q$, which consists of three edges from a Steiner point $S$ on the front face to $A$, $B$ and $C$; the edge to $C$ crosses the fold $AB$ of $Q$ at $M$, bends there, and continues on the back face (dashed). Right: the unfolding $P$ of $Q$ cut along $T$. Each edge of $T$ and the two arcs of $\partial P$ mapped onto it have the same color, and following $\partial P$ along the arrows from $C$ passes the nodes of $T$ in the order $C,S,A,S,B,S$ (Lemma~\ref{lem:boundary}); the subscripts number the occurrences of a point of $T$ in this order. The corners $M_1,M_2$ of $P$ (open circles) are the occurrences of $M$, which is not a node.}
\label{fig:running}
\end{figure}
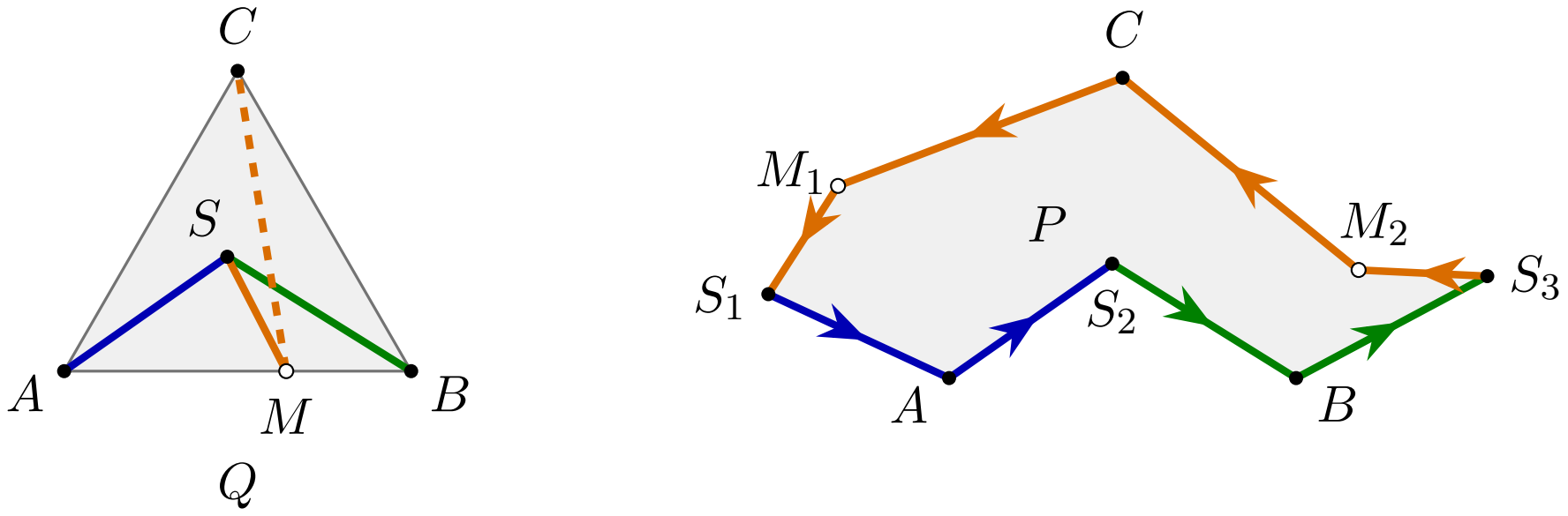

When $N$ is the set of nodes, we write $T$ for $T_N$. By Lemma~\ref{lem:boundary}(i), a leaf $x$ of $T$ has one occurrence, whose interior angle $2\pi-\kappa_x$ is less than $2\pi$, so $\kappa_x>0$ and $x$ is a vertex; hence a Steiner point has degree $3$ or more, and a point that is not a node has two occurrences, with interior angles summing to $2\pi$ (Figure~\ref{fig:running}).

\begin{definition}[Vertex Matching Diagram~\cite{DKU}]
\label{def:vmd}
Let $(P,f_0,f_1)$ be a common unfolding of convex polyhedra $Q^0,Q^1$. Its Vertex Matching Diagram (VMD) $B$ is the bipartite multigraph on the disjoint union of $T^0$ and $T^1$ with one edge for each $p\in\partial P$, joining $f_0(p)$ and $f_1(p)$. Each point $u\in T^0\sqcup T^1$ carries the weight $z_u=e^{i\kappa_u}$.
\end{definition}

This is a variant for common unfoldings of the diagram that \cite{DKU} defines for dissections, and it generalizes the spreading sequence of \cite{ADKU}.

By Lemma~\ref{lem:boundary}(i), the edges of $B$ at a point $x\in T^s$ are its occurrences, so $x$ has degree $\deg x$ in $B$, and $\deg x=2$ unless $x$ is a node. A component of $B$ containing a node can be infinite: for a square $P$ of perimeter $4$ and suitable $c_0,c_1$ with $c_1-c_0\notin\mathbb Q$, gluing $\partial P$ to itself by $\eta\mapsto c_s-\eta$ in the arc length $\eta$ gives, by Alexandrov's theorem~\cite{Alexandrov}, convex polyhedra $Q^0,Q^1$ with the common unfolding $P$; the composition of the two gluings is the shift by $c_1-c_0$, and the components containing a node are infinite paths.

\begin{theorem}[Finiteness]
\label{thm:fin-generic}
Let $(P,f_0,f_1)$ be a common unfolding of a generic pair $(Q^0,Q^1)$ of convex polyhedra. Then the components of its VMD $B$ containing a node of $T^0$ or $T^1$ are finite graphs.
\end{theorem}

\begin{proof}
\emph{Links and rays.} Let $\Gamma$ be a connected component of $B$ containing a node. Call a link a path in $\Gamma$ between nodes, not necessarily distinct, whose other points are not nodes, and a ray an infinite path in $\Gamma$ from a node whose other points are not nodes. Extending an edge of $\Gamma$ in both directions through points that are not nodes, which have degree $2$, reaches a node in at least one direction, since otherwise we would obtain a component of $B$ without nodes. Hence every edge of $\Gamma$ lies on exactly one link or ray. For $s=0,1$, let $\Gamma^s$ be the finite set of nodes of $T^s$ in $\Gamma$, let $\ell(\Gamma)$ and $\rho(\Gamma)$ be the numbers of links and rays in $\Gamma$, and set
\[\delta_s(\Gamma)=\sum_{x\in\Gamma^s}(2-\deg x).\]

\emph{Balance of angles.} The sum $\sum_{p\in\Gamma}\bigl(\alpha(p)-\pi\bigr)$ over the edges $p$ of $\Gamma$ has finitely many nonzero terms, at corners of $P$. The edges of $\Gamma$ are the occurrences of the points of $T^s$ in $\Gamma$, for either $s$, and by Lemma~\ref{lem:boundary}(i) the occurrences of $x$ contribute $\pi(2-\deg x)-\kappa_x$, which is $0$ unless $x$ is a node. Grouping the terms by $f_0(p)$ and by $f_1(p)$ gives
\[\pi\,\delta_0(\Gamma)-\sum_{x\in\Gamma^0}\kappa_x=\pi\,\delta_1(\Gamma)-\sum_{x\in\Gamma^1}\kappa_x.\]
Since $\kappa_x=0$ at Steiner points, the set $V_\Gamma$ of vertices in $\Gamma$ satisfies $\kappa(V_\Gamma)\in\pi\mathbb Z$. Every vertex is a node, so the nonempty sets $V_\Gamma$ partition $V(Q^0)\sqcup V(Q^1)$; if three components contained vertices, grouping these sets into three unions would give a partition excluded by genericity, so at most two components of $B$ contain vertices.

\emph{Counting degrees.} Counting the ends of the links and rays at the nodes gives $\sum_{x\in\Gamma^0\sqcup\Gamma^1}\deg x=2\ell(\Gamma)+\rho(\Gamma)$. Since a path between nodes is a concatenation of links, the links connect the nodes of $\Gamma$, so $\ell(\Gamma)\ge|\Gamma^0|+|\Gamma^1|-1$, that is, $\delta_0(\Gamma)+\delta_1(\Gamma)\le2-\rho(\Gamma)$. If $\Gamma$ contains no vertex, its nodes are Steiner points, of degree $3$ or more, and $\delta_0(\Gamma)+\delta_1(\Gamma)<0$. The sum of $\delta_0(\Gamma)+\delta_1(\Gamma)$ over $\Gamma$ is $\sum_x(2-\deg x)$ over the nodes of $T^0$ and $T^1$, which is $4$ since they are trees, while the at most two components containing vertices contribute at most $2-\rho(\Gamma)$ each and the others negative amounts. Hence exactly two components contain nodes, both contain vertices and have no rays, and each is the union of its finitely many links.
\end{proof}

\section{Gluing equations and area}
\label{sec:equations}

\begin{definition}[Signed area]
\label{def:area}
For complex numbers $x_0,\dots,x_m$, regarded as a cyclic sequence ($x_{m+1}=x_0$), we write the signed area of the closed polygonal line joining them in order as
\[\mathcal A(x_0,\dots,x_m)=\frac12\sum_{k=0}^{m}\operatorname{Im}(\bar x_kx_{k+1}).\]
\end{definition}

$\mathcal A$ does not depend on the starting term, changes sign when the order is reversed, and is preserved by every orientation-preserving isometry $\eta\mapsto\gamma+c\eta$, $|c|=1$; deleting the terms strictly between $x_i$ and $x_j$ ($i<j$) decreases it by $\mathcal A(x_i,\dots,x_j)$.

\begin{definition}[Gluing equations]
\label{def:gluing}
Let $T$ be a finite tree with a tour, and let a weight $z_u\in\mathbb C$ with $|z_u|=1$ be given at each node $u$, such that $\prod_uz_u=1$. A node $u$ with $z_u\ne1$ is called a vertex, and the other nodes are called Steiner points. For an edge $e$, traversed by the tour from the visit $b^-$ to the visit $a^-$ and from $a^+$ to $b^+$, let $c_e=\prod_{u\in T_{e,y}}z_u$, where $y$ is the node visited at $a^\pm$. The gluing equations of $(T,z)$ are the equations
\begin{equation}\label{eq:gluing}
\zeta_{b^+}=\zeta_{a^+}+c_e\,(\zeta_{b^-}-\zeta_{a^-}),
\end{equation}
one for each edge $e$, in tuples $\zeta=(\zeta_t)$ of complex numbers indexed by the visits $t$. The polygonal line of $\zeta$ joins the $\zeta_t$ in the order of the tour (Figure~\ref{fig:formal}), and $\mathcal A(\zeta)$ denotes its signed area.
\end{definition}

Exchanging the two traversals of $e$ exchanges $a^\pm$ with $b^\mp$ and replaces $c_e$ by $\prod_{u\notin T_{e,y}}z_u=1/c_e$, which gives the same equation. For an unfolding $(P,f)$ of $Q$ and a finite set $N$ containing the nodes of its cut tree, we give $T_N$ the weights $z_u$ of its nodes and the tour of Lemma~\ref{lem:boundary}(ii), whose visits are the points of $X_N$. By Theorem~\ref{thm:gauss-bonnet} and the remark after Definition~\ref{def:polyhedron}, $(T_N,z)$ satisfies Definition~\ref{def:gluing}; its vertices are those of $Q$, and the points of $N$ that are not nodes of $T$ are Steiner points of degree $2$.

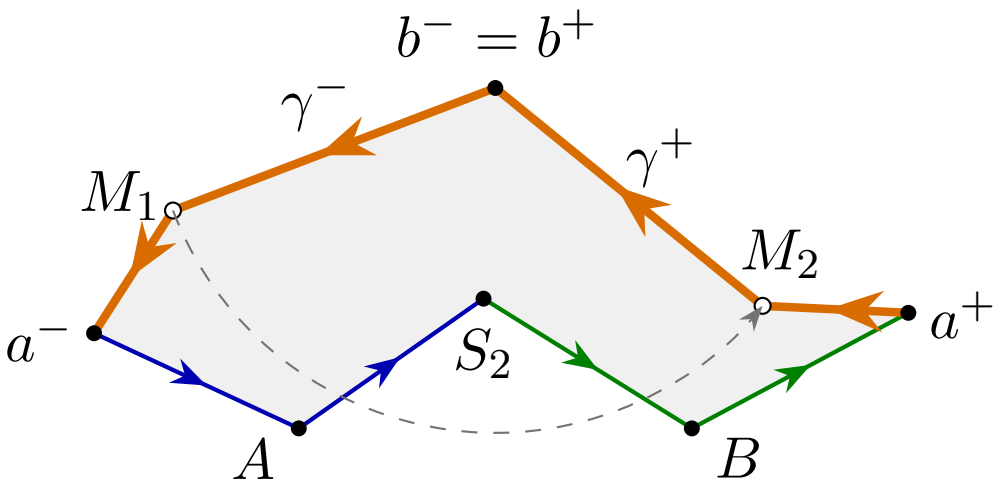
\begin{figure}[t]
\centering
\begin{tikzpicture}
\fill[black!6] (1.3000,2.2517)--(-0.8320,1.4411)--(-1.3540,0.6293)--(0.0000,0.0000)--(1.2220,0.8580)--(2.6000,0.0000)--(4.0320,0.7644)--(3.0680,0.8106)--cycle;
\draw[armSC,line width=1.6pt,postaction={decorate},decoration={markings,mark=at position 0.55 with {\arrow{Stealth}}}] (1.3000,2.2517)--(-0.8320,1.4411);
\draw[armSC,line width=1.6pt,postaction={decorate},decoration={markings,mark=at position 0.55 with {\arrow{Stealth}}}] (-0.8320,1.4411)--(-1.3540,0.6293);
\draw[armSA,line width=0.8pt,postaction={decorate},decoration={markings,mark=at position 0.55 with {\arrow{Stealth}}}] (-1.3540,0.6293)--(0.0000,0.0000);
\draw[armSA,line width=0.8pt,postaction={decorate},decoration={markings,mark=at position 0.55 with {\arrow{Stealth}}}] (0.0000,0.0000)--(1.2220,0.8580);
\draw[armSB,line width=0.8pt,postaction={decorate},decoration={markings,mark=at position 0.55 with {\arrow{Stealth}}}] (1.2220,0.8580)--(2.6000,0.0000);
\draw[armSB,line width=0.8pt,postaction={decorate},decoration={markings,mark=at position 0.55 with {\arrow{Stealth}}}] (2.6000,0.0000)--(4.0320,0.7644);
\draw[armSC,line width=1.6pt,postaction={decorate},decoration={markings,mark=at position 0.55 with {\arrow{Stealth}}}] (4.0320,0.7644)--(3.0680,0.8106);
\draw[armSC,line width=1.6pt,postaction={decorate},decoration={markings,mark=at position 0.55 with {\arrow{Stealth}}}] (3.0680,0.8106)--(1.3000,2.2517);
\fill (1.3000,2.2517) circle (1.5pt);
\node at (1.3118,2.6155) {$b^-=b^+$};
\fill (-1.3540,0.6293) circle (1.5pt);
\node at (-1.7168,0.5994) {$a^-$};
\fill (4.0320,0.7644) circle (1.5pt);
\node at (4.3959,0.7539) {$a^+$};
\fill (0.0000,0.0000) circle (1.5pt);
\node at (-0.3020,-0.2032) {$A$};
\fill (2.6000,0.0000) circle (1.5pt);
\node at (2.9083,-0.1935) {$B$};
\fill (1.2220,0.8580) circle (1.5pt);
\node at (1.2220,0.4940) {$S_2$};
\fill[white] (-0.8320,1.4411) circle (1.5pt);\draw (-0.8320,1.4411) circle (1.5pt);
\node at (-1.1820,1.5411) {$M_1$};
\fill[white] (3.0680,0.8106) circle (1.5pt);\draw (3.0680,0.8106) circle (1.5pt);
\node at (3.1882,1.1542) {$M_2$};
\node at (0.1139,2.1623) {$\gamma^-$};
\node at (2.3975,1.7931) {$\gamma^+$};
\draw[black!55,dashed,-{Stealth}] (-0.8320,1.4411) arc[start angle=-159.183,delta angle=120.000,radius=2.2809];
\end{tikzpicture}
\caption{Lemma~\ref{lem:rotation} for the edge $e$ of Figure~\ref{fig:running} joining $x=C$ and $y=S$. Between $a^-=S_1$ and $a^+=S_3$ the boundary runs around $T_{e,y}$, whose nodes are $S,A,B$, so $c_e=z_Sz_Az_B=e^{2\pi i/3}$, and $K_e$ is the rotation by $2\pi/3$ about $C$; it maps $\gamma^-$, from $b^-=C$ through $M_1$ to $a^-$, onto $\gamma^+$, from $a^+$ through $M_2$ to $b^+=C$ (dashed arc).}
\label{fig:rotation}
\end{figure}

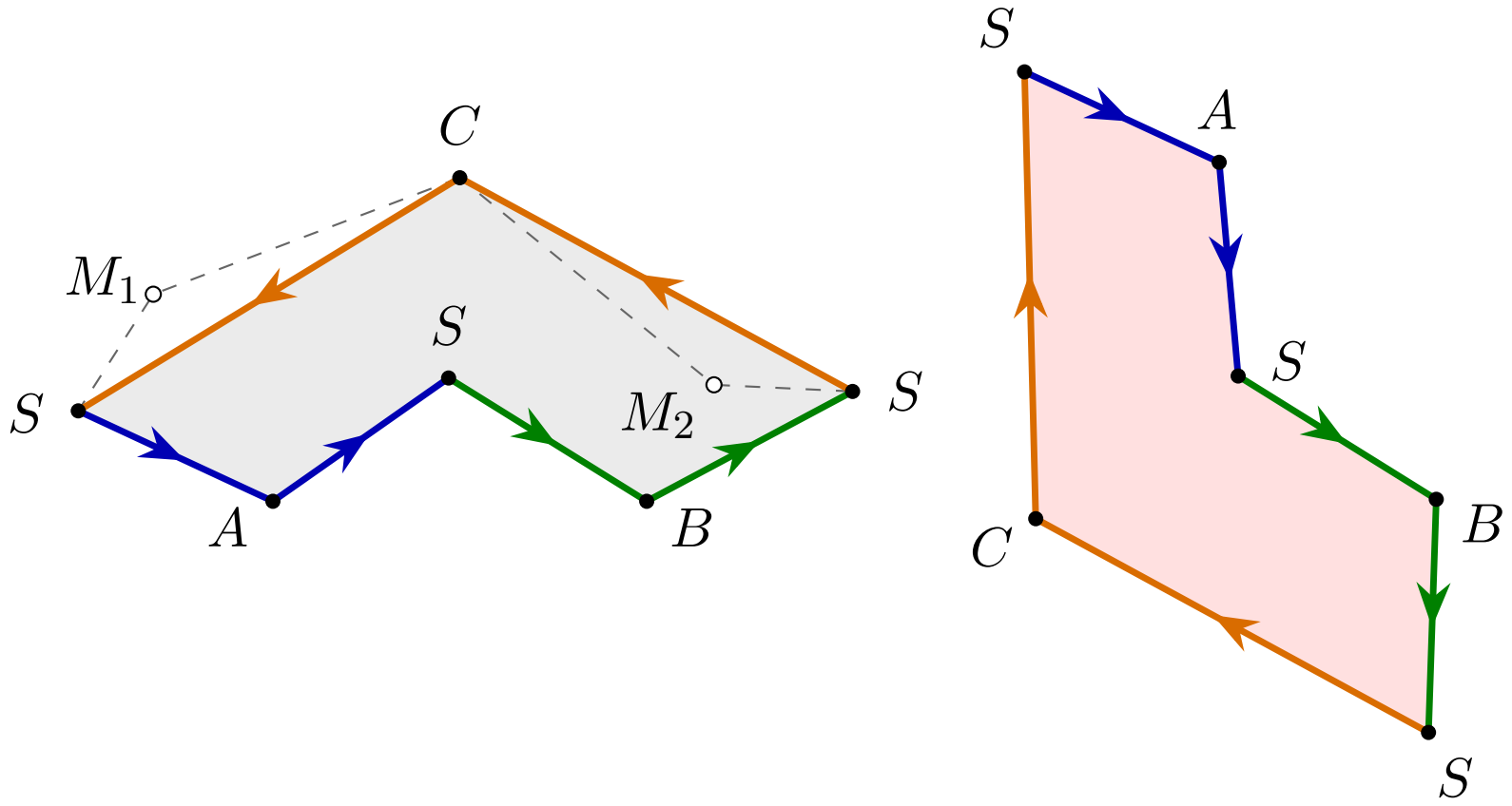
\begin{figure}[t]
\centering
\begin{tikzpicture}
\begin{scope}[xshift=0cm]
\fill[black!8] (1.3000,2.2517)--(-1.3540,0.6293)--(0.0000,0.0000)--(1.2220,0.8580)--(2.6000,0.0000)--(4.0320,0.7644)--cycle;
\draw[black!60,dashed] (1.3000,2.2517)--(-0.8320,1.4411)--(-1.3540,0.6293)--(0.0000,0.0000)--(1.2220,0.8580)--(2.6000,0.0000)--(4.0320,0.7644)--(3.0680,0.8106)--cycle;
\fill[white] (-0.8320,1.4411) circle (1.5pt);\draw (-0.8320,1.4411) circle (1.5pt);
\node at (-1.1820,1.5411) {$M_1$};
\fill[white] (3.0680,0.8106) circle (1.5pt);\draw (3.0680,0.8106) circle (1.5pt);
\node at (2.6807,0.5976) {$M_2$};
\draw[armSC,line width=1.3pt,postaction={decorate},decoration={markings,mark=at position 0.55 with {\arrow{Stealth}}}] (1.3000,2.2517)--(-1.3540,0.6293);
\draw[armSA,line width=1.3pt,postaction={decorate},decoration={markings,mark=at position 0.55 with {\arrow{Stealth}}}] (-1.3540,0.6293)--(0.0000,0.0000);
\draw[armSA,line width=1.3pt,postaction={decorate},decoration={markings,mark=at position 0.55 with {\arrow{Stealth}}}] (0.0000,0.0000)--(1.2220,0.8580);
\draw[armSB,line width=1.3pt,postaction={decorate},decoration={markings,mark=at position 0.55 with {\arrow{Stealth}}}] (1.2220,0.8580)--(2.6000,0.0000);
\draw[armSB,line width=1.3pt,postaction={decorate},decoration={markings,mark=at position 0.55 with {\arrow{Stealth}}}] (2.6000,0.0000)--(4.0320,0.7644);
\draw[armSC,line width=1.3pt,postaction={decorate},decoration={markings,mark=at position 0.55 with {\arrow{Stealth}}}] (4.0320,0.7644)--(1.3000,2.2517);
\fill (1.3000,2.2517) circle (1.5pt);
\node at (1.3000,2.6157) {$C$};
\fill (-1.3540,0.6293) circle (1.5pt);
\node at (-1.7177,0.6127) {$S$};
\fill (0.0000,0.0000) circle (1.5pt);
\node at (-0.3152,-0.1820) {$A$};
\fill (1.2220,0.8580) circle (1.5pt);
\node at (1.2220,1.2220) {$S$};
\fill (2.6000,0.0000) circle (1.5pt);
\node at (2.9152,-0.1820) {$B$};
\fill (4.0320,0.7644) circle (1.5pt);
\node at (4.3960,0.7662) {$S$};
\end{scope}
\begin{scope}[xshift=5.36cm]
\fill[red!12] (-0.0540,-0.1213)--(-0.1320,2.9884)--(1.2220,2.3591)--(1.3540,0.8718)--(2.7320,0.0138)--(2.6780,-1.6086)--cycle;
\draw[armSC,line width=1.3pt,postaction={decorate},decoration={markings,mark=at position 0.55 with {\arrow{Stealth}}}] (-0.0540,-0.1213)--(-0.1320,2.9884);
\draw[armSA,line width=1.3pt,postaction={decorate},decoration={markings,mark=at position 0.55 with {\arrow{Stealth}}}] (-0.1320,2.9884)--(1.2220,2.3591);
\draw[armSA,line width=1.3pt,postaction={decorate},decoration={markings,mark=at position 0.55 with {\arrow{Stealth}}}] (1.2220,2.3591)--(1.3540,0.8718);
\draw[armSB,line width=1.3pt,postaction={decorate},decoration={markings,mark=at position 0.55 with {\arrow{Stealth}}}] (1.3540,0.8718)--(2.7320,0.0138);
\draw[armSB,line width=1.3pt,postaction={decorate},decoration={markings,mark=at position 0.55 with {\arrow{Stealth}}}] (2.7320,0.0138)--(2.6780,-1.6086);
\draw[armSC,line width=1.3pt,postaction={decorate},decoration={markings,mark=at position 0.55 with {\arrow{Stealth}}}] (2.6780,-1.6086)--(-0.0540,-0.1213);
\fill (-0.0540,-0.1213) circle (1.5pt);
\node at (-0.3601,-0.3183) {$C$};
\fill (-0.1320,2.9884) circle (1.5pt);
\node at (-0.3282,3.2950) {$S$};
\fill (1.2220,2.3591) circle (1.5pt);
\node at (1.2044,2.7227) {$A$};
\fill (1.3540,0.8718) circle (1.5pt);
\node at (1.7027,0.9764) {$S$};
\fill (2.7320,0.0138) circle (1.5pt);
\node at (3.0557,-0.1527) {$B$};
\fill (2.6780,-1.6086) circle (1.5pt);
\node at (2.8616,-1.9229) {$S$};
\end{scope}
\end{tikzpicture}
\caption{Polygonal lines of solutions $\zeta$ of the gluing equations of $(T,z)$ for the cut tree $T$ of Figure~\ref{fig:running} with the tour $C,S,A,S,B,S$. Left: for the weights $z_u=e^{i\kappa_u}$ of $Q$, the solution whose terms are the occurrences of the nodes on $\partial P$; the line differs from $\partial P$ (dashed) only at the corners $M_1,M_2$, by two triangles exchanged by $K_e$ of Figure~\ref{fig:rotation}, so $\mathcal A(\zeta)=\operatorname{area}(P)$ (Lemma~\ref{lem:actual}). Right: one $\zeta$ for the weights $\sigma(z_u)$, with $\sigma$ as in the example after Definition~\ref{def:separated}, so that $\theta_v=2\pi/3$ at each vertex; the line runs clockwise and $\mathcal A(\zeta)<0$ (Lemma~\ref{lem:definite}).}
\label{fig:formal}
\end{figure}

\begin{lemma}[Gluing of the two arcs of an edge]
\label{lem:rotation}
Let $(P,f)$ and $N$ be as above, let an edge $e$ of $T_N$ join $x$ and $y$, and let $\gamma^-$, from $b^-$ to $a^-$, and $\gamma^+$, from $a^+$ to $b^+$, be the arcs of Lemma~\ref{lem:boundary}(ii) that traverse $e$ from $x$ to $y$ and from $y$ to $x$, so that $a^\pm$ are occurrences of $y$ and $b^\pm$ of $x$. Then
\[K_e(\eta)=a^++c_e(\eta-a^-)\]
maps each point of $\gamma^-$ to the occurrence on $\gamma^+$ of the same point of $T$ (Figure~\ref{fig:rotation}). In particular, $K_e(b^-)=b^+$, and the actual positions $(q)_{q\in X_N}$ satisfy the gluing equations of $(T_N,z)$.
\end{lemma}

\begin{proof}
Let $\nu$ be the unit tangent of $\partial P$ arriving at $a^-$, and $\tau$ the sum of $\pi-\alpha(p)$ over the points $p$ from $a^-$ to $a^+$, both included (once if $a^-=a^+$), so that the unit tangent leaving $a^+$ is $e^{i\tau}\nu$. Follow $\gamma^-$ backward from $a^-$ and $\gamma^+$ forward from $a^+$ at unit speed. By Lemma~\ref{lem:boundary}(ii), at each time the two paths are at the two occurrences $p,p'$ of a point of $e$, where $\alpha(p)+\alpha(p')=2\pi$, so they turn by the same angle $\alpha(p)-\pi=\pi-\alpha(p')$. Hence $\gamma^+$ is the image of $\gamma^-$ under $\eta\mapsto a^++c(\eta-a^-)$ with $c(-\nu)=e^{i\tau}\nu$, that is, $c=-e^{i\tau}$.

By Lemma~\ref{lem:boundary}(ii) and the remark after Definition~\ref{def:tour}, from $a^-$ to $a^+$ the boundary runs along both arcs of each edge between nodes of $T_{e,y}$, where the turnings cancel in pairs, and through the $\deg u$ occurrences of each node $u$ of $T_{e,y}$, where it turns by $\pi\deg u-2\pi+\kappa_u$ (Lemma~\ref{lem:boundary}(i); $\deg u$ is also the degree of $u$ in $T_N$). As $\sum_{u\in T_{e,y}}\deg u=2|T_{e,y}|-1$, we get $\tau=\sum_{u\in T_{e,y}}\kappa_u-\pi$, so $c=c_e$. Finally, $K_e(b^-)=b^+$ is \eqref{eq:gluing} for $e$ and $\zeta=(q)_{q\in X_N}$.
\end{proof}

\begin{lemma}[Area of an unfolding]
\label{lem:actual}
Let $(P,f)$ and $N$ be as above. Then $\mathcal A\bigl((q)_{q\in X_N}\bigr)=\operatorname{area}(P)>0$.
\end{lemma}

\begin{proof}
Let $N'$ be the union of $N$ and the images of the corners of $P$. Between consecutive points of $X_{N'}$ the boundary has no corner, so the polygonal line through $X_{N'}$ in boundary order is the counterclockwise $\partial P$, of signed area $\operatorname{area}(P)$. For an edge $e$ of $T_N$, let $p_1,\dots,p_k$ be the points of $X_{N'}$ strictly inside $\gamma^-$, in the notation of Lemma~\ref{lem:rotation}; by that lemma, those strictly inside $\gamma^+$ are $K_e(p_k),\dots,K_e(p_1)$. Deleting all of them decreases the signed area by
\[\mathcal A(b^-,p_1,\dots,p_k,a^-)+\mathcal A\bigl(K_e(a^-),K_e(p_k),\dots,K_e(p_1),K_e(b^-)\bigr)=0,\]
since $K_e$ is an orientation-preserving isometry and $\mathcal A$ changes sign when the order is reversed. Doing this for every edge leaves the polygonal line through $X_N$.
\end{proof}

We now apply this to both cut trees of a common unfolding $(P,f_0,f_1)$ such that the components of its VMD $B$ containing a node are finite, as for a generic pair by Theorem~\ref{thm:fin-generic}. Let $E\subset\partial P$ be the set of edges of these components. Since the edges of $B$ at a point of $T^s$ are its occurrences and lie in its component, $N_s=f_s(E)$ contains the nodes of $T^s$ and $X_{N_s}=E$, for $s=0,1$. We write $T^s_E$ for $T^s_{N_s}$ with the tour of Lemma~\ref{lem:boundary}(ii); both tours visit the points of $E$ in boundary order, which we write $p_0,\dots,p_m$.

\begin{definition}[Gluing equations of a common unfolding]
\label{def:W}
For weights $w=(w_u)$ at the points $u\in T^0\sqcup T^1$ such that $(T^0_E,w)$ and $(T^1_E,w)$ satisfy Definition~\ref{def:gluing}, the gluing equations of $B$ with the weights $w$ are those of $(T^0_E,w)$ and of $(T^1_E,w)$, in $\zeta\in\mathbb C^E$, and $W(w)\subset\mathbb C^E$ denotes the space of their solutions. For $\zeta\in\mathbb C^E$ we write $\zeta_k=\zeta_{p_k}$ and $\mathcal A(\zeta)=\mathcal A(\zeta_0,\dots,\zeta_m)$.
\end{definition}

By Lemmas~\ref{lem:rotation} and~\ref{lem:actual} for $(P,f_0)$ and $(P,f_1)$, the actual positions $\zeta^P=(p)_{p\in E}$ lie in $W(z)$, and $\mathcal A(\zeta^P)=\operatorname{area}(P)>0$.

\section{Field embeddings and the sign of the area}
\label{sec:embeddings}

The coefficients $c_e$ of the gluing equations of $B$ with the weights $z$ are products of the numbers $z_v$, so they lie in the field $F$ of Definition~\ref{def:separated}. For a field embedding $\sigma\colon F\to\mathbb C$, we write $\sigma z=(\sigma(z_u))_u$ and $\sigma\zeta=(\sigma(\zeta_p))_{p\in E}$ for $\zeta\in F^E$.

\begin{lemma}[Compatibility with field embeddings]
\label{lem:compat}
Let $(P,f_0,f_1)$ and $E$ be as in Section~\ref{sec:equations}, and let $\sigma\colon F\to\mathbb C$ be a unitary field embedding. Then $\mathcal A=0$ on $W(z)$ if and only if $\mathcal A=0$ on $W(\sigma z)$.
\end{lemma}

\begin{proof}
Since $\sigma$ is unitary and $\prod_u\sigma(z_u)=\sigma\bigl(\prod_uz_u\bigr)=1$ over the nodes of $T^s_E$, the weights $\sigma z$ satisfy Definition~\ref{def:gluing} on $T^0_E$ and $T^1_E$, and the gluing equations with the weights $\sigma z$ have the coefficients $\sigma(c_e)$.

\emph{Bases.} The gluing equations with the weights $z$ have coefficients in $F$, so row reduction over $F$, which is also row reduction over $\mathbb C$, gives a basis $\beta_1,\dots,\beta_n\in F^E$ of $W(z)$. Since $\sigma$ is an isomorphism of $F$ onto $\sigma(F)$, applying it to this row reduction gives a row reduction of the gluing equations with the weights $\sigma z$, with the same pivots, so $\sigma\beta_1,\dots,\sigma\beta_n$ form a basis of $W(\sigma z)$.

\emph{Polarization.} For $\zeta,\zeta'\in\mathbb C^E$, with indices modulo $m+1$, set
\[D(\zeta,\zeta')=\sum_{k=0}^{m}\bigl(\bar\zeta_k\zeta'_{k+1}-\bar\zeta_{k+1}\zeta'_k\bigr).\]
$D$ is conjugate-linear in $\zeta$ and linear in $\zeta'$, and $D(\zeta,\zeta)=4i\,\mathcal A(\zeta)$, since $\bar ab-a\bar b=2i\operatorname{Im}(\bar ab)$. By polarization, $\mathcal A=0$ on a complex subspace if and only if $D=0$ on pairs of its elements. Hence $\mathcal A=0$ on $W(z)$ if and only if $D(\beta_j,\beta_l)=0$ for all $j,l$, and $\mathcal A=0$ on $W(\sigma z)$ if and only if $D(\sigma\beta_j,\sigma\beta_l)=0$ for all $j,l$.

\emph{Conjugation.} Since $\bar z_u=1/z_u$, $F$ is closed under complex conjugation, and the embeddings $a\mapsto\sigma(\bar a)$ and $a\mapsto\overline{\sigma(a)}$ of $F$ agree on the $z_u$, as $\sigma$ is unitary; hence $\sigma(\bar a)=\overline{\sigma(a)}$ for $a\in F$. Thus $\sigma\bigl(D(\beta_j,\beta_l)\bigr)=D(\sigma\beta_j,\sigma\beta_l)$, and since $\sigma$ is injective, one is $0$ if and only if the other is.
\end{proof}

For rotations $R_1,\dots,R_k$ about points $o_1,\dots,o_k$, where $k\ge0$, and a point $p$, we write
\[\Phi(p)=\bigl(p,\,o_1,\,R_1p,\,o_2,\,R_2R_1p,\,\dots,\,o_k,\,R_k\cdots R_1p\bigr)\]
for the cyclic sequence that rotates $p$ about the centers in turn, and $K=R_k\cdots R_1$. For any points $p,p'$,
\begin{equation}\label{eq:shift}
\mathcal A\bigl(\Phi(p)\bigr)=\mathcal A\bigl(\Phi(p')\bigr)+\mathcal A(p,p',Kp',Kp).
\end{equation}
Indeed, let $p_j=R_j\cdots R_1p$ and $p'_j=R_j\cdots R_1p'$. Since $R_j$ maps the triangle $(p_{j-1},p'_{j-1},o_j)$ to $(p_j,p'_j,o_j)$, so that $\mathcal A(p_{j-1},p'_{j-1},o_j)+\mathcal A(o_j,p'_j,p_j)=0$, inserting $p'_{j-1}$ before and $p'_j$ after each $o_j$ in $\Phi(p)$ does not change the signed area, nor does replacing then $p'_j,p_j,p'_j$ by $p'_j$ for $0<j<k$. This gives $(p,p'_0,o_1,p'_1,\dots,o_k,p'_k,p_k)$, and deleting the terms strictly between $p'_0$ and $p'_k$ decreases the signed area by $\mathcal A(\Phi(p'))$ and leaves $(p,p',Kp',Kp)$.

\begin{lemma}[Reduction to rotations]
\label{lem:rotations}
Let $(T,z)$ be as in Definition~\ref{def:gluing} and $\zeta$ a solution of its gluing equations, and fix a visit $t_0$ as the start of the tour. Let $u_1,\dots,u_r$ be the vertices of $(T,z)$ in the order of their first visits, $o_k$ the position of $\zeta$ at the first visit of $u_k$, and $R_k$ the rotation $\eta\mapsto o_k+z_{u_k}(\eta-o_k)$ about $o_k$. Then $R_r\cdots R_1$ is the identity, and $\mathcal A(\zeta)=\mathcal A\bigl(\Phi(\zeta_{t_0})\bigr)$.
\end{lemma}

\begin{proof}
Let $e$ be an edge and $x,y$ its ends with the start of the tour in $T_{e,x}$, so that the tour traverses $e$ first from a visit $b^-$ of $x$ to a visit $a^-$ of $y$, and later from $a^+$ to $b^+$. By the remark after Definition~\ref{def:tour}, the visits of the nodes in $T_{e,y}$ are those from $a^-$ to $a^+$, so the vertices in $T_{e,y}$ are consecutive in $u_1,\dots,u_r$; let $\Phi_e$ and $J_e$ be $\Phi$ and $K$ for their rotations. We show by induction on $|T_{e,y}|$ that $J_e(\eta)=\zeta_{a^+}+c_e(\eta-\zeta_{a^-})$, so that $J_e\zeta_{b^-}=\zeta_{b^+}$ by \eqref{eq:gluing}, and that the part of the polygonal line of $\zeta$ from $b^-$ to $b^+$ satisfies
\[\mathcal A(\zeta_{b^-},\zeta_{a^-},\dots,\zeta_{a^+},\zeta_{b^+})=\mathcal A\bigl(\Phi_e(\zeta_{b^-})\bigr).\]

Let $y_0=\zeta_{a^-},y_1,\dots,y_h=\zeta_{a^+}$ be the positions at the visits of $y$ from $a^-$ to $a^+$ ($h=0$ if $y$ is a leaf). Between $y_{j-1}$ and $y_j$ the tour runs through $T_{e',y'}$ for an edge $e'\ne e$ from $y$ to a neighbour $y'$, so by the induction hypothesis $J_{e'}y_{j-1}=y_j$, and that part of the polygonal line may be replaced by $\Phi_{e'}(y_{j-1})$ without changing the signed area. If $y$ is a vertex, its first visit is $a^-$, so its rotation, about $y_0$, comes first among those of $T_{e,y}$. Concatenating, the part from $a^-$ to $a^+$ may be replaced by $\Phi_e(y_0)$, which ends at $J_ey_0$. Hence $J_e\zeta_{a^-}=\zeta_{a^+}$, so $J_e$, whose linear part is $c_e$, has the stated form, and the left side above is $\mathcal A(\zeta_{b^-},\Phi_e(\zeta_{a^-}),\zeta_{b^+})=\mathcal A(\Phi_e(\zeta_{a^-}))+\mathcal A(\zeta_{b^-},\zeta_{a^-},\zeta_{a^+},\zeta_{b^+})$, which is $\mathcal A(\Phi_e(\zeta_{b^-}))$ by \eqref{eq:shift}.

The same argument at the node visited at $t_0$, with all its edges, shows that $R_r\cdots R_1$ fixes $\zeta_{t_0}$ and that $\mathcal A(\zeta)=\mathcal A(\Phi(\zeta_{t_0}))$. The linear part of $R_r\cdots R_1$ is $\prod_uz_u=1$, so it is the identity.
\end{proof}

\begin{lemma}[Semidefiniteness]
\label{lem:definite}
Let $(T,z)$ be as in Definition~\ref{def:gluing}, $\varepsilon\in\{1,-1\}$, and for each vertex $u$ let $\theta_u$ be a real number with $z_u=e^{i\theta_u}$. If $\varepsilon\theta_u>0$ for all vertices $u$ and $\sum_u\theta_u=2\pi\varepsilon$, the sum running over the vertices, then $\varepsilon\mathcal A(\zeta)\le0$ for every solution $\zeta$ of the gluing equations of $(T,z)$.
\end{lemma}

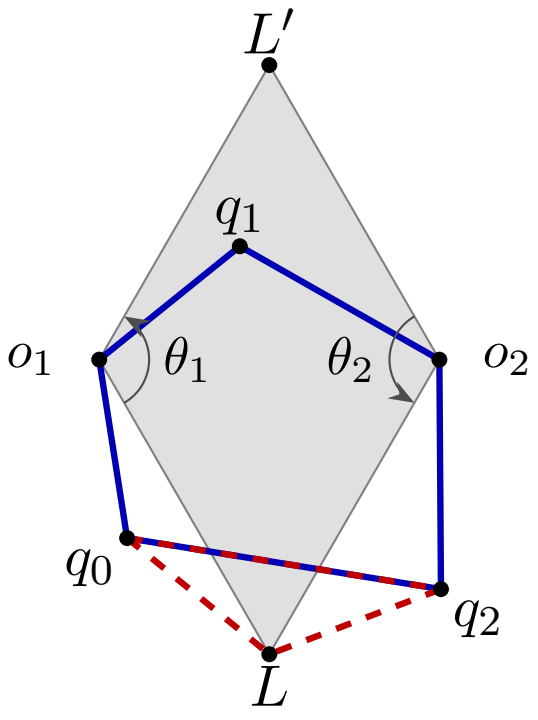
\begin{figure}[t]
\centering
\begin{tikzpicture}
\fill[black!12] (1.1250,-1.9486)--(0.0000,0.0000)--(1.1250,1.9486)--(2.2500,0.0000)--cycle;
\draw[black!50] (1.1250,-1.9486)--(0.0000,0.0000)--(1.1250,1.9486)--(2.2500,0.0000)--cycle;
\draw[blue!70!black,line width=1.2pt] (0.1845,-1.1804)--(0.0000,0.0000)--(0.9300,0.7500)--(2.2500,0.0000)--(2.2605,-1.5182)--cycle;
\draw[red!75!black,line width=1.2pt,dashed] (0.1845,-1.1804)--(1.1250,-1.9486)--(2.2605,-1.5182)--cycle;
\node[font=\small,inner sep=0pt] at (-0.4500,-0.0000) {$o_1$};
\draw[black!70,-{Stealth}] (0.1650,-0.2858) arc[start angle=-60.000,delta angle=120.000,radius=0.3300];
\node[font=\small] at (0.5850,0.0000) {$\theta_1$};
\node[font=\small,inner sep=0pt] at (2.7000,0.0000) {$o_2$};
\draw[black!70,-{Stealth}] (2.0850,0.2858) arc[start angle=120.000,delta angle=120.000,radius=0.3300];
\node[font=\small] at (1.6650,0.0000) {$\theta_2$};
\fill (0.1845,-1.1804) circle (1.5pt);
\node[anchor=north east,inner sep=2pt] at (0.1845,-1.1804) {$q_0$};
\fill (0.0000,0.0000) circle (1.5pt);
\fill (0.9300,0.7500) circle (1.5pt);
\node[anchor=south,inner sep=2pt] at (0.9300,0.7500) {$q_1$};
\fill (2.2500,0.0000) circle (1.5pt);
\fill (2.2605,-1.5182) circle (1.5pt);
\node[anchor=north west,inner sep=2pt] at (2.2605,-1.5182) {$q_2$};
\fill (1.1250,-1.9486) circle (1.5pt);
\node[anchor=north,inner sep=2pt] at (1.1250,-1.9486) {$L$};
\fill (1.1250,1.9486) circle (1.5pt);
\node[anchor=south,inner sep=2pt] at (1.1250,1.9486) {$L'$};
\end{tikzpicture}
\caption{Composition of two rotations in the proof of Lemma~\ref{lem:definite} with $o_1=0$ and $o_2=d>0$, $\theta_1=\theta_2=2\pi/3$. The signed area of the pentagon (solid) is the sum of those of the triangle (dashed) and the shaded quadrilateral $(L,o_1,L',o_2)$, where $L'=R_1L$.}
\label{fig:tworot}
\end{figure}

\begin{proof}
The case $\varepsilon=-1$ is transformed into the case $\varepsilon=1$ by complex conjugation: if $\zeta$ is a solution for $(T,z)$, then $\bar\zeta$ is a solution for $(T,\bar z)$, where $\bar z_u=e^{-i\theta_u}$, and $\mathcal A(\bar\zeta)=-\mathcal A(\zeta)$.

Let $\varepsilon=1$. Since $z_u\ne1$, no $\theta_u$ equals $2\pi$, so there are at least two vertices, and by Lemma~\ref{lem:rotations} it suffices to show the following by induction on $r\ge2$: if $R_k$ is the rotation about $o_k$ by angle $\theta_k>0$ for $k=1,\dots,r$, $\sum_k\theta_k=2\pi$ and $R_r\cdots R_1$ is the identity, then $\mathcal A(\Phi(q_0))\le0$ for every $q_0$.

If $r=2$, then $R_2=R_1^{-1}$, so $o_1=o_2$ and $\Phi(q_0)=(q_0,o_1,R_1q_0,o_1,q_0)$ has signed area $0$. Let $r\ge3$, and set $q_k=R_k\cdots R_1q_0$. Since $0<\theta_1+\theta_2<2\pi$, $R_2R_1$ is the rotation by $\theta_1+\theta_2$ about a unique center $L$. Set $L'=R_1L$; then $R_2L'=L$ (Figure~\ref{fig:tworot}), and \eqref{eq:shift} for $R_1,R_2$ with $p=q_0$ and $p'=L$ gives
\[\mathcal A(q_0,o_1,q_1,o_2,q_2)=\mathcal A(L,o_1,L',o_2,L)+\mathcal A(q_0,L,L,q_2)=\mathcal A(L,o_1,L',o_2)+\mathcal A(q_0,L,q_2).\]
Hence $\mathcal A(\Phi(q_0))=\mathcal A(q_0,L,q_2,o_3,q_3,\dots,o_r,q_r)+\mathcal A(L,o_1,L',o_2)$, and the first term is $\le0$ by the induction hypothesis for the $r-1$ rotations $R_2R_1,R_3,\dots,R_r$. It remains to show $\mathcal A(L,o_1,L',o_2)\le0$. Applying an orientation-preserving isometry, we may assume $o_1=0$, $o_2=d\ge0$. Setting $\lambda_k=e^{i\theta_k}$, we have $R_1\eta=\lambda_1\eta$, $R_2\eta=d+\lambda_2(\eta-d)$, $L=d(1-\lambda_2)/(1-\lambda_1\lambda_2)$ and $L'=\lambda_1L$, so
\[\mathcal A(L,o_1,L',o_2)=\tfrac12\operatorname{Im}\bigl(\overline{\lambda_1L}\,d+dL\bigr)=\tfrac d2\operatorname{Im}\bigl((1-\lambda_1)L\bigr)=\tfrac{d^2}2\operatorname{Im}\frac{(1-\lambda_1)(1-\lambda_2)}{1-\lambda_1\lambda_2}.\]
Setting $\varphi_k=\theta_k/2>0$, from $1-e^{i\theta}=-2i\sin(\theta/2)e^{i\theta/2}$ we get
\[\mathcal A(L,o_1,L',o_2)=-\frac{d^2\sin\varphi_1\sin\varphi_2}{\sin(\varphi_1+\varphi_2)}\le0,\]
since $\varphi_1+\varphi_2<\pi$.
\end{proof}

\begin{lemma}[Sign of the area]
\label{lem:sign}
Let $(Q^0,Q^1)$ be Galois separated, with $\sigma$ and $\theta_v$ as in Definition~\ref{def:separated}, and let $(P,f_0,f_1)$ and $E$ be as in Section~\ref{sec:equations}. If $\zeta\in\mathbb C^E$ satisfies the gluing equations of $(T^0_E,\sigma z)$, then $\mathcal A(\zeta)\le0$; if it satisfies those of $(T^1_E,\sigma z)$, then $\mathcal A(\zeta)\ge0$. In particular, $\mathcal A=0$ on $W(\sigma z)$.
\end{lemma}

\begin{proof}
For $u\in T^s$, $\sigma(z_u)$ is $e^{i\theta_u}$ if $u$ is a vertex of $Q^s$ and $1$ otherwise, so $\prod_u\sigma(z_u)=\sigma(1)=1$ over the nodes of $T^s_E$, and, as $\sigma$ is injective, the vertices of $(T^s_E,\sigma z)$ are those of $Q^s$. The tour of $T^s_E$ visits the points of $E$ in boundary order, so $\mathcal A(\zeta)$ is the signed area of the polygonal line of $\zeta$ in it. By (S1) and (S2), Lemma~\ref{lem:definite} with $\varepsilon=1$ for $s=0$ and with $\varepsilon=-1$ for $s=1$ gives the claim.
\end{proof}

\section{Proofs of the main results}
\label{sec:proof}

\begin{proof}[Proof of Theorem~\ref{thm:main}]
Suppose that the pair $(Q^0,Q^1)$ is generic and Galois separated, with $\sigma$ and $\theta_v$ as in Definition~\ref{def:separated}, and that $(P,f_0,f_1)$ is a common unfolding. By Theorem~\ref{thm:fin-generic}, the components of its VMD containing a node are finite, so the actual positions $\zeta^P$ lie in $W(z)$ and $\mathcal A(\zeta^P)=\operatorname{area}(P)>0$ (Section~\ref{sec:equations}). By Lemma~\ref{lem:sign}, $\mathcal A=0$ on $W(\sigma z)$. Since $\sigma$ is unitary, Lemma~\ref{lem:compat} gives $\mathcal A=0$ on $W(z)$, contradicting $\mathcal A(\zeta^P)>0$.
\end{proof}

\begin{lemma}[Algebraically independent exponentials]
\label{lem:exp-indep}
Let $S$ be a finite set. For all $\theta=(\theta_w)\in\mathbb R^S$ outside a countable union of closed sets of measure zero, the numbers $e^{i\theta_w}$, $w\in S$, are algebraically independent over $\mathbb Q$.
\end{lemma}

\begin{proof}
For a nonzero polynomial $g$ with rational coefficients in variables indexed by $S$, the function $\theta\mapsto g\bigl((e^{i\theta_w})_{w\in S}\bigr)$ is a nonzero trigonometric polynomial, since its Fourier coefficients are the coefficients of $g$; it is real analytic, so its zero set is closed and has measure zero. There are countably many such $g$.
\end{proof}

\begin{lemma}[Genericity from independence]
\label{lem:alg-generic}
Let $Q^0,Q^1$ be convex polyhedra and $v_s\in V(Q^s)$ for $s=0,1$. If the numbers $z_v$ for $v\in\bigl(V(Q^0)\setminus\{v_0\}\bigr)\sqcup\bigl(V(Q^1)\setminus\{v_1\}\bigr)$ are algebraically independent over $\mathbb Q$, then the pair $(Q^0,Q^1)$ is generic.
\end{lemma}

\begin{proof}
Write $V_s=V(Q^s)$ and $V'_s=V_s\setminus\{v_s\}$. By Theorem~\ref{thm:gauss-bonnet}, $z_{v_s}=\prod_{v\in V'_s}z_v^{-1}$. A Laurent monomial in the $z_v$, $v\in V'_0\sqcup V'_1$, equals $1$ only if all its exponents are $0$, since otherwise clearing denominators gives a nonzero polynomial relation. Let $X\subset V_0\sqcup V_1$ satisfy $\kappa(X)\in\pi\mathbb Z$, and set $I=X\cap V_0$ and $J=X\cap V_1$. Then $\bigl(\prod_{v\in I}z_v\prod_{v\in J}z_v^{-1}\bigr)^2=1$. After substituting $z_{v_0}$, a vertex $v\in V'_0$ has exponent $2$ if $v\in I\not\ni v_0$, $-2$ if $v\notin I\ni v_0$, and $0$ otherwise; as all exponents vanish, $I$ is $\emptyset$ or $V_0$, and likewise $J$ is $\emptyset$ or $V_1$. Hence every such $X$ is a union of some of $V_0,V_1$, and no three disjoint nonempty ones exist.
\end{proof}

\begin{lemma}[Galois separation from independence]
\label{lem:alg-separated}
Let $Q^0,Q^1$ be convex polyhedra and $v_s\in V(Q^s)$ for $s=0,1$. If the numbers $z_v$ for $v\in\bigl(V(Q^0)\setminus\{v_0\}\bigr)\sqcup\bigl(V(Q^1)\setminus\{v_1\}\bigr)$ are algebraically independent over $\mathbb Q$, then the pair $(Q^0,Q^1)$ is Galois separated.
\end{lemma}

\begin{proof}
Write $V_s=V(Q^s)$ and $V'_s=V_s\setminus\{v_s\}$. By Theorem~\ref{thm:gauss-bonnet}, $z_{v_s}=\prod_{v\in V'_s}z_v^{-1}$, so $F=\mathbb Q(z_v:v\in V'_0\sqcup V'_1)$, a field of rational functions in these $z_v$. The set of $\theta=(\theta_v)\in\mathbb R^{V'_0\sqcup V'_1}$ with $\theta_v>0$ for all $v\in V'_0$, $\sum_{v\in V'_0}\theta_v<2\pi$, $\theta_v<0$ for all $v\in V'_1$ and $\sum_{v\in V'_1}\theta_v>-2\pi$ is open and nonempty. By Lemma~\ref{lem:exp-indep}, it contains $\theta$ for which the numbers $e^{i\theta_v}$ are algebraically independent, and the substitution $z_v\mapsto e^{i\theta_v}$ defines a field embedding $\sigma\colon F\to\mathbb C$. Set $\theta_{v_0}=2\pi-\sum_{v\in V'_0}\theta_v>0$ and $\theta_{v_1}=-2\pi-\sum_{v\in V'_1}\theta_v<0$. Then $\sigma(z_{v_s})=\prod_{v\in V'_s}e^{-i\theta_v}=e^{i\theta_{v_s}}$ for $s=0,1$, so $\sigma$ is unitary, and $\sigma$ and the $\theta_v$ satisfy (S1) and (S2).
\end{proof}

\begin{proof}[Proof of Corollary~\ref{cor:almost-all}]
By Lemma~\ref{lem:exp-indep}, the set $Z$ of $\kappa\in\mathbb R^{r_0-1}\times\mathbb R^{r_1-1}$ for which the numbers $e^{i\kappa_w}$ are not algebraically independent over $\mathbb Q$ is a countable union of closed sets of measure zero. If $\kappa\notin Z$ is the vector of curvatures of $Q^0$ and $Q^1$ as in the corollary, the numbers $z_v$ for $v\ne v^0_{r_0},v^1_{r_1}$ are algebraically independent, so the pair $(Q^0,Q^1)$ is generic by Lemma~\ref{lem:alg-generic} and Galois separated by Lemma~\ref{lem:alg-separated}, and has no common unfolding by Theorem~\ref{thm:main}.
\end{proof}

\section{Concluding remarks}
\label{sec:conclusion}

\emph{Genericity.} Genericity is used only to show that the components of the VMD containing a node are finite (Theorem~\ref{thm:fin-generic}). We do not know the answer to the following question.

\begin{question}
Is there a Galois separated pair of convex polyhedra with a common unfolding?
\end{question}

By the proof of Theorem~\ref{thm:main}, a common unfolding of a Galois separated pair would have a VMD with an infinite component containing a node.

\emph{Doubly covered triangles.} Let two angles of each of two triangles be algebraic, the four angles being linearly independent over $\mathbb Q$. The vertex of angle $\theta$ of a doubly covered triangle has $z_v=e^{-2i\theta}$, so these four numbers $z_v$ are algebraically independent by the Lindemann--Weierstrass theorem \cite{Baker} applied to the four numbers $-2i\theta$. By Lemmas~\ref{lem:alg-generic} and~\ref{lem:alg-separated} and Theorem~\ref{thm:main}, the two doubly covered triangles have no common unfolding with any number of vertices, in contrast to the lower bound of \cite{ADKU} on the number of vertices.

\emph{Platonic solids.} If all curvatures are rational multiples of $\pi$, the numbers $z_v$ are roots of unity, and Galois separation is a condition on the finitely many automorphisms of a cyclotomic field, which can fail. On a Platonic solid with $r$ vertices, all curvatures equal $4\pi/r$, and $r$ is even. Genericity fails for every pair that contains a Platonic solid $Q$: for a set $I$ of $r/2$ vertices of $Q$, the three sets $I$, $V(Q)\setminus I$, and the vertex set of the other polyhedron have $\kappa\in\{\pm2\pi,\pm4\pi\}$. Galois separation fails too: a field embedding maps $z_v=e^{4\pi i/r}$, a root of unity of order $r/2$, to a root of unity of the same order, while (S1) or (S2) would require all $\theta_v$ on the Platonic solid, where the $\sigma(z_v)$ are equal, to be $2\pi/r$ or all to be $-2\pi/r$, for which $e^{i\theta_v}$ has order $r$. Our method therefore does not apply to the Open Problem as it stands: showing that a pair containing a Platonic solid has no common unfolding along these lines would need new arguments both for the finiteness of the components of the VMD containing a node and for the opposite signs.

\section*{AI Statement}
Large language models were used to derive the first version of the proofs, which the authors then generalized and reorganized into the present form, to produce the example of Figure~\ref{fig:dihedra} and the figures, and to draft and revise the text: Claude Opus 5.5 (Anthropic), used through Claude Code, and GPT-6.1 Sol and GPT-6.2 Astra (OpenAI), used through Codex. The authors checked all proofs and are responsible for the content of the paper. Numerical computations were used only to test the statements and to draw the figures; no proof relies on them.

\end{document}